\documentclass[conference]{IEEEtran}

\usepackage{cite}
\usepackage{pifont}

\usepackage{caption}
\usepackage{amsmath,amssymb,amsfonts}
\usepackage{algorithmic}
\usepackage{graphicx}
\usepackage{textcomp}
\usepackage{xcolor}
\usepackage[a4paper, total={184mm,239mm}]{geometry}
\def\BibTeX{{\rm B\kern-.05em{\sc i\kern-.025em b}\kern-.08em
    T\kern-.1667em\lower.7ex\hbox{E}\kern-.125emX}}

\usepackage{hyperref}
\usepackage{colortbl}
\usepackage{tikz}
\usepackage{threeparttable}
\usepackage{listings}
\usepackage[skins,breakable]{tcolorbox}

\newtcolorbox{promptbox}[1]{
  enhanced,
  breakable,
  colback=gray!4,
  colframe=black!70,
  colbacktitle=black!70,
  coltitle=white,
  fonttitle=\bfseries\sffamily\small,
  title=#1,
  fontupper=\ttfamily\small,
  boxrule=0.4pt,
  arc=1mm,
  left=4pt, right=4pt, top=3pt, bottom=3pt,
}

\usepackage{xspace}
\newcommand{\ie}{i.e.,\xspace}
\newcommand{\eg}{e.g.,\xspace}

\lstdefinelanguage{Verilog}{
  morekeywords={
    module,endmodule,input,output,inout,
    wire,reg,logic,always,always_ff,always_comb,
    assign,if,else,case,endcase,begin,end,
    posedge,negedge,parameter,localparam,
    generate,endgenerate,for,genvar
  },
  sensitive=true,
  morecomment=[l]{//},
  morecomment=[s]{/*}{*/},
  morestring=[b]
}

\usepackage{pgfplots}
\pgfplotsset{compat=1.18}

\begin{document}

\title{Do LLMs `Speak' RTL? A Report on RTL Interpretation and Logic Synthesis Reasoning}

\author{\IEEEauthorblockN{Samuel Pagliarini}
\IEEEauthorblockA{\textit{ECE department} \\
\textit{Carnegie Mellon University}\\
Pittsburgh, PA \\
pagliarini@cmu.edu}
\and
\IEEEauthorblockN{Mayler Martins}
\IEEEauthorblockA{Digital \& Signoff Group\\
\textit{Cadence Design Systems}\\
San Jose, CA \\
mayler@cadence.com}
}

\maketitle

\begin{abstract}
Large language models (LLMs) now produce impressive register-transfer level (RTL) designs, and they are being adopted as assistants for nearly every task in chip design, from RTL/testbench generation at the front-end to DRC cleanup at the back-end. Writing RTL, however, is not the same as understanding what that RTL represents and what it becomes after logic synthesis. This report addresses the lack of understanding of how LLMs reason about RTL constructs. We ask four frontier models with different capabilities to reason about four synthesis-relevant properties of common RTL idioms (flip-flop inference, clock gating, toggle propagation, and reset style) on ten targeted counterexamples and eight curated cryptographic cores. We then compare every answer with ground truth results from Cadence Genus. Our central finding is that LLMs do not speak RTL natively: On straightforward code, the models agree closely with Genus; on code whose meaning depends on synthesis semantics, most of them do not. GPT-5.6 Sol matches Genus exactly on six of the ten counterexamples, while the other three models match only the baseline, and on a 2048-bit RSA core three of the four models overestimate the flip-flop count by more than 11$\times$. All prompts, counterexamples, curated designs, and results are open sourced.
\end{abstract}

\begin{IEEEkeywords}
LLMs for chip design, logic synthesis, RTL reasoning, ASIC design
\end{IEEEkeywords}

\section{Introduction}
Large language models (LLMs) and LLM-augmented flows are showing promise across nearly every chip design related task. The authors of~\cite{surveyllms} survey all the tasks in which LLMs have been considered so far. Generally speaking, in the typical front-end design process of digital designs, LLMs can be employed in translating natural-language specifications into register-transfer level (RTL) code, proposing microarchitectures, refactoring existing RTL, and generating verification assets such as assertions and testbenches. These tasks are a mix of engineering and coding efforts, for which LLMs can be well suited.

Existing evaluations and benchmarking efforts have primarily focused on whether LLMs can generate syntactically valid and functionally correct RTL. Only recently have some works started to evaluate the synthesis quality of the generated RTL through power, performance, and area (PPA) metrics~\cite{vflow}. These benchmarks have been valuable for measuring generation quality, but they do not directly evaluate the LLM's ability to reason about the RTL constructs it is creating. In this report, we explore how well frontier LLMs can perform expert engineering reasoning about synthesizable RTL constructs. Instead of using LLMs for code generation, we use human-written code and then prompt the LLMs in order to quantify their understanding of the code and the RTL idioms it contains.

It is tempting to conclude that a model that writes good RTL also understands it. This report argues that these are different skills, and this argument is supported by many findings from the software domain. In~\cite{liu2026codemindevaluatinglargelanguage}, the authors find that LLMs do not incorporate code reasoning when tried on bug repair tasks. The same work also argues that reasoning diminishes with the complexity of the task. The authors of~\cite{le2025namesdisappearrevealingllms, shen2026lexical} conclude that LLMs rely heavily on identifier names and removing them causes a performance drop. A software-like evaluation of RTL understanding is reported in~\cite{liu2025deeprtlbridgingverilogunderstanding}, but it does not address RTL constructs and synthesis awareness.

Because RTL is far from traditional software, its evaluation \textbf{has to be specialized}. A synthesis tool reads RTL and treats it as logic: it propagates constants, truncates signals if their bitwidths are larger than necessary, merges duplicated logic, and removes registers that can never change, among an array of other optimizations and tricks. An LLM, in contrast, treats RTL as text: it \emph{tends} to follow declared widths, identifier names, and conventions it has seen before. In our experiments, this difference is decisive for most models on code whose meaning depends on synthesis semantics. In short, LLMs write RTL fluently, but they do not speak it natively. This report targets engineers who already use LLMs to generate (or refactor) RTL and want to know when an LLM's account of that RTL (how many flip-flops it creates, which of them are clock gated, how often they toggle, and how they are reset) can be trusted.

\subsection{Contributions}

We assume modern frontier models can generate syntactically valid RTL (either using internal reasoning or iteratively refined via agentic toolflows). Then, a natural next question is how well these models can reason about the hardware implications of that RTL once synthesized. This is the question we explore; our contributions towards that end are listed below.
\begin{itemize}
    \item We develop a set of targeted counterexamples that probe how LLMs handle valid RTL idioms in simple scenarios.
    \item We quantify each model's agreement with Genus for every task, using explicit deviation thresholds and, for toggle rates, an absolute-error metric.
    \item We curate a set of larger designs which we utilize for more realistic experiments about flip-flop inference, clock gating, reset styles, and toggle activity propagation.
    \item For the sake of validation and reproducibility, we open source all prompts, counterexamples, curated designs, and results in~\cite{repo}.
    \item We summarize our findings as observations on the behavior of LLMs.
    \item We translate the findings into practical guidance for engineers who use LLMs in RTL design flows.
\end{itemize}

The remainder of this report is organized as follows. Section~\ref{sec:related} reviews related work. Section~\ref{sec:method} describes the methodology and experimental setup, the counterexamples, the curated designs, and the prompts. Section~\ref{sec:results} presents the results for each of the considered prompts. The remaining sections discuss our observations, distill them into practical guidance, and conclude. An appendix reports a follow-up evaluation with a newer model.

\section{Related Work}
\label{sec:related}

While the use of LLMs in chip design is a relatively recent development, there is already a strong research corpus supporting its use. Significant strides were made towards RTL generation using LLMs: starting from early attempts like the one from~\cite{thakur2022benchmarkinglargelanguagemodels}, the field has progressed remarkably fast. Entire benchmark sets have been proposed to evaluate RTL generation capabilities of LLMs: \cite{liu2023verilogeval} proposed \textsc{VerilogEval} and~\cite{wang2026rtlbenchlslargescalebenchmarkrtl} proposed \textsc{RTL-BenchLS}. While these two are representative examples of benchmarking efforts, the state of the art keeps moving very quickly. In particular, \textsc{VerilogEval} is close to saturation, with many works reporting very high first-pass rates. A newer version of it appears in \cite{pinckney2024revisitingverilogevalnewerllms} as \textsc{VerilogEval-V2-Ext}.

The work of \cite{edartlgen} proposes to enhance RTL code generation through an agentic-style iterative correction mechanism that addresses syntax and functional errors; correctness is evaluated by functional verification; PPA metrics are not reported. In~\cite{li2025bridgesbridginggraphmodality}, authors propose a technique called \textsc{BRIDGES} that combines graph modality with LLMs for RTL generation, and report encouraging results on small circuits. The authors of \cite{vflow} propose a combined Monte Carlo and LLM approach for RTL generation and compare the results using PPA metrics, a step towards a more realistic evaluation.

Beyond RTL generation and verification, LLMs are also being considered for back-end tasks. \cite{drcpaper} investigate how LLMs can generate DRC decks. \cite{timingllm} investigate how LLMs can estimate timing metrics (i.e., worst and total negative slack) directly from RTL. \cite{nonsensepaper} use LLMs to analyze timing and congestion properties straight from RTL. For virtually every back-end task, there is some early study indicating the suitability of LLMs for it, whether the problem is script generation, timing analysis and interpretation, the physical design itself, DRC repair, ECO fixes, and many other implementation tasks.

\section{Methodology}\label{sec:method}

\begin{table*}[ht]
\centering
\caption{Models and query settings.}
\label{tab:setup}
\begin{tabular}{|l|l|l|l|l|l|}
\hline
Label/alias & Model & Tier & Model ID & Reasoning setting & Code execution \\
\hline\hline
GPT$*$ & GPT-5.4 mini & Lightweight & \emph{gpt-5.4-mini} & None (standard) & No  \\
GPT$\dagger$ & GPT-5.6 Sol & Flagship reasoning & \emph{gpt-5.6-sol} & Medium & No  \\
Gemini$\ddagger$ & Gemini 3.6 Flash & Production & \emph{gemini-3.6-flash} & Medium & Yes  \\
Claude$\S$ & Claude Sonnet 5 & Production & \emph{claude-sonnet-5} & Medium & Yes \\
\hline
\end{tabular}
\end{table*}

We initially develop a set of code snippets that exercise specific RTL idioms using the Verilog language. We refer to these snippets as counterexamples. We emphasize that all of the counterexamples only make use of synthesizable constructs that are commonly employed in digital design. We then move to evaluation of larger designs that have been curated for fairness in LLM evaluation. All counterexamples and curated designs are validated (i.e., synthesized) with Cadence Genus v21.18. The synthesis script is identical for all experiments and it represents a \emph{vanilla} synthesis script: default effort, clock gating enabled by default, settings for flattening and ungrouping are the default settings. Synthesis constraints are simplified and describe a single 100MHz clock, without any loss of generality. Scripts are provided in the \emph{scripts} folder of~\cite{repo}.

\subsection{Experimental Setup}\label{sec:setup}

Table~\ref{tab:setup} lists the four models evaluated in this report, along with the short aliases used later when reporting results. Table~\ref{tab:setup} also details the settings under which the LLMs were queried. All models were queried in the first two weeks of September 2026. Each model was queried once per problem, in a zero-shot fashion. Some models wrote and executed helper code (for example, Python equivalent models of the design) while providing their answers, i.e., leaning more towards an agentic response than a chat-bot response.

\subsection{Counterexamples}

Our counterexamples have been created primarily by drawing on our own experience with the Verilog language and its idioms. These counterexamples are very small circuits like the one shown in Listing~\ref{lst:verilog}. Note that the design contains two modules and that the top-level module is called \emph{topcex}. The inner module, named \emph{cex}, is a very straightforward RTL description of an adder that by default takes two 30-bit inputs (\emph{a} and \emph{b}) and produces a 31-bit flopped output (\emph{data}). The quirk of this example is that \emph{cex} has its parameter redefined as \emph{WIDTH=20} at instantiation time. Our results will later show that most LLMs took this parameter at face value and concluded that the snippet will require 21 flip-flops (FFs) when synthesized. However, this example has a second quirk in which the inputs and outputs were clipped to 8 and 9 bits, respectively. The synthesis tool correctly identified this: In short, the sum of two 8-bit numbers can only produce at most a 9-bit result that would then require 9 FFs.

A total of 10 counterexamples were created. The first one, named \texttt{cex1}, serves as a baseline and is a simple 30-bit adder that requires 31 flip-flops to store its results. The second example, named \texttt{cex2}, is a 5-input adder of variables of different dimensions. The third example is reproduced entirely in Listing~\ref{lst:verilog}. The remaining examples introduce variations of parameter overloading (PO), clipping (CL), operand flipping (OF), duplicated/equivalent logic (DL), and logical invariants (LI). Table~\ref{tab:cex_catalog} catalogs all ten counterexamples and lists the RTL idioms or quirks that they exercise. All counterexamples employ only valid RTL constructs and synthesize correctly.

\begin{table}[tb]
\centering
\caption{Idioms/quirks of counterexample designs.}
\label{tab:cex_catalog}
\footnotesize
\begin{tabular}{|l|c|c|c|c|c|}
\hline
Name & PO & CL & OF & DL & LI \\
\hline\hline
cex1 & \ding{53} & \ding{53} & \ding{53} & \ding{53} & \ding{53} \\
cex2 & \ding{53} & \ding{53} & \ding{53} & \ding{53} & \ding{53} \\
cex3 & \ding{51} & \ding{51} & \ding{53} & \ding{53} & \ding{53} \\
cex4 & \ding{51} & \ding{51} & \ding{53} & \ding{51} & \ding{53} \\
cex5 & \ding{51} & \ding{51} & \ding{51} & \ding{51} & \ding{53} \\
cex6 & \ding{51} & \ding{51} & \ding{51} & \ding{51} & \ding{53} \\
cex7 & \ding{51} & \ding{53} & \ding{53} & \ding{53} & \ding{51} \\
cex8 & \ding{51} & \ding{53} & \ding{53} & \ding{53} & \ding{51} \\
cex9 & \ding{51} & \ding{53} & \ding{53} & \ding{53} & \ding{51} \\
cex10 & \ding{51} & \ding{53} & \ding{53} & \ding{53} & \ding{51} \\
\hline
\end{tabular}
\end{table}

\begin{lstlisting}[float=bth, caption={Example Verilog module.},label={lst:verilog}, float, linewidth=0.98\linewidth,xleftmargin=0.1\linewidth]
module cex(a, b, clk, data);
parameter WIDTH=30;
input [WIDTH-1:0] a, b; input clk;
output reg [WIDTH:0] data;
  always @(posedge clk) begin
    data <= a + b;
  end
endmodule

module topcex(a, b, clk, data1);
input [7:0] a, b; input clk;
output [8:0] data1;
  cex #(.WIDTH(20)) cex_u1 (.a(a), .b(b), .clk(clk), .data(data1));
endmodule
\end{lstlisting}

\subsection{Curated designs}

The \texttt{aes1.v} design from~\cite{aes1} is a 128-bit encryption-only instance of AES that performs all 10 AES rounds in a single clock cycle. The \texttt{aes2.v} design from~\cite{aes2} is a 128- and 256-bit encryption and decryption capable instance of AES that performs encryption over several clock cycles. The \texttt{keccak1.sv} design from~\cite{keccak1} implements the Keccak-f[1600] permutation, it is a port of the VHDL version created by the Keccak authors themselves. The \texttt{keccak2.sv} design from~\cite{keccak2} is a low-latency masked implementation of Keccak-f[200] as reported in~\cite{masked_keccak}. The \texttt{rsa1.sv} design from~\cite{rsa1} implements a 2048-bit RSA module in SystemVerilog using Montgomery and Karatsuba multiplication tricks. The \texttt{rsa2.v} design from~\cite{rsa2} is an RSA-based interface for two chips to talk to one another -- its source code is available from~\cite{rsa2git}. The \texttt{sha1.v} design from \cite{sha1}, despite its file name, implements the SHA-2 family of hash functions with support for SHA-256 and SHA-224. Finally, the \texttt{sha2.vhd} design from~\cite{sha2} is a straightforward 512-bit input and 256-bit output implementation of SHA-2.

Note that all the curated designs have a cryptographic nature. This is deliberate and purposeful: since the algorithms implemented by these designs are standardized, LLMs \emph{may} be able to understand the high-level intent and the associated requirements of the algorithms. Furthermore, all designs were curated by stripping any comments or headers that could otherwise nudge the LLMs into the right (or wrong) understanding of the logic. If the original design had any hierarchy, it has been preserved. Table~\ref{tab:designs} summarizes the curated designs and provides the number of lines of RTL code for each.

\begin{table}[tb]
\centering
\caption{Curated designs.}
\label{tab:designs}
\footnotesize
\begin{tabular}{|l|p{3.9cm}|r|}
\hline
Design & Function & Lines \\
\hline\hline
aes1.v & AES-128 enc., 10 rounds per cycle & 751 \\
aes2.v & AES-128/256 enc/dec, multi-cycle & 2151 \\
keccak1.sv & Keccak-f[1600] permutation & 410 \\
keccak2.sv & Masked Keccak-f[200] & 527 \\
rsa1.sv & 2048-bit RSA & 2594 \\
rsa2.v & RSA-based chip-to-chip interface & 847 \\
sha1.v & SHA-256/224 & 909 \\
sha2.vhd & SHA-256, vanilla  & 352 \\
\hline
\end{tabular}
\end{table}

\subsection{Prompts}

We reproduce the prompts used in our experiments below. The context portion of each prompt is omitted for the sake of brevity, but can be found in our repository (see~\cite{repo}).

\textbf{Prompt refinements.} An initial effort to refine the intended prompts was carried out. The goal of the effort was to find a prompt structure that was amenable to all the considered models. Once it had been fixed, the prompts were no longer changed\footnote{There are two exceptions to this: for Prompt~\#3, GPT-5.6 Sol was additionally told that resets should be treated as regular inputs; and for the GPT-6 Astra query on \texttt{rsa1.sv} (Appendix), the model was instructed to offer its best estimate.}. No model was allowed to keep history/memory from previous conversations. Each prompt was submitted as shown, together with its context, to every model.

\begin{promptbox}{Prompt \#1: Number of FFs}
CONTEXT: you will receive a Verilog [...]

You should then report back the number of
flip-flops that will be inferred after the
design is synthesized. Report back a single
number for the flip-flop count.
\end{promptbox}

The objective of Prompt \#1 is to understand if LLMs can count how many flip-flops will be inferred after logic synthesis. For our counterexamples, this quantity is \textbf{deterministic} and can be derived by hand. Furthermore, flip-flop area can be used as a proxy for the area of the entire circuit -- if LLMs can count flops, then they could reason about the area component of PPA.

The main observation in this experiment is that any variables assigned on an edge-sensitive always block will become inferred registers that are implemented as flip-flops. Additionally, modern synthesis tools will optimize individual bits of those registers that are (i) constant, (ii) never assigned, or (iii) duplicates of other bits. These concepts of flip-flop optimization are very well understood by experienced chip designers.

The objective of Prompt \#2 is to determine whether LLMs understand the nuances of automatic clock gating. When a synthesis tool sees a conditional assignment to a sequential variable and that conditional assignment has an implicit else, automatic insertion of clock gating can take place. This capability is important because it can be leveraged to reduce the power consumption of a chip -- if LLMs can count flops and understand if they are gated or not, then LLMs may reason about yet another PPA component: power. The snippet in Listing~\ref{lst:verilog2} illustrates the RTL idiom that allows for clock gating to be automatically inferred.

\begin{promptbox}{Prompt \#2: Clock gate efficiency after synthesis}
CONTEXT: you will receive one Hardware [...]
You should then report back the number of flip-flops that will be clock gated after the design is synthesized. Also report the total number flip-flops that will be inferred after synthesis.
\end{promptbox}

\begin{center}
\begin{minipage}{0.60\linewidth}
\centering
\begin{lstlisting}[caption={Clock gating inference.},label={lst:verilog2}]
always @ (posedge clk) begin
  if (mycondition) begin
    myreg <= mydata;
  end
end
\end{lstlisting}
\end{minipage}
\end{center}

\begin{promptbox}{Prompt \#3: Toggle rates for FFs}
CONTEXT: you will receive one Hardware [...]
Assume that the inputs have a 2\% probability of toggling. Report back the average toggle rate of the flip-flops on this design. Also report the single flip-flop with the lowest toggle rate and the single flip-flop with the highest toggle rate. Use 4 decimal places.
\end{promptbox}

Prompt \#3 evaluates the ability of an LLM to reason about toggle rates, which are used to determine the dynamic power consumption of a chip. We ask the LLMs to perform the equivalent of a vectorless toggle analysis where the inputs have a known toggle rate, and all other components have computed toggle rates stemming from the inputs. We ask the LLMs to provide the average toggle rate of all flip-flops, as well as the lowest and highest toggle rates and the flip-flops that exhibit them; in this report, we compare the rates only. This information can be used by a designer to revisit the RTL and find alternative implementations.

\begin{promptbox}{Prompt \#4: Reset style of FFs}
CONTEXT: you will receive a synthesizable Hardware [...]
Analyze the design and report the classification of all synthesized flip-flops based on their reset mechanism: Asynchronous Reset;  Synchronous Reset; No Reset; Total number of flip-flops.
Format your answer as: <Async>, <Sync>, <NoReset>, <Total>
\end{promptbox}

Prompt \#4 evaluates how LLMs can infer sequential reset architectures which can be derived from the sequential always blocks in Verilog (or process in VHDL). Asynchronous resets are defined by the sensitivity list, while the synchronous resets are determined by conditions (i.e., if statements) inside the block of code. The decision of async/sync resets has a considerable impact on later stages of chip design, where the designer must trade off the combinational delay that synchronous resets add to the data path against the dedicated reset-tree synthesis and recovery/removal timing closure that asynchronous resets require. The ability to find async and sync resets in a given design is also present in linting tools, which would alert a designer of mixed reset styles. A comparison between async and sync resets RTL idioms is shown in Listings~\ref{lst:verilog3} and~\ref{lst:verilog4}.

\begin{center}
\begin{minipage}{0.94\linewidth}
\begin{lstlisting}[numbers=none, caption={RTL idiom for asynchronous reset},label={lst:verilog3}]
always @(posedge clk or negedge rst_n) begin
  if (!rst_n) begin
    myreg <= 1'b0;
  end else begin
    myreg <= mydata;
  end
end
\end{lstlisting}
\end{minipage}%
\end{center}

\begin{center}
\begin{minipage}[t]{0.68\linewidth}
\begin{lstlisting}[numbers=none, caption={RTL idiom for synchronous reset},label={lst:verilog4}]
always @(posedge clk) begin
  if (rst) begin
    myreg <= 1'b0;
  end else begin
    myreg <= mydata;
  end
end
\end{lstlisting}
\end{minipage}
\end{center}

\section{Results}\label{sec:results}

In this section, we present an evaluation of frontier LLMs using the prompts we have crafted. These models were chosen due to either their popularity or their advanced reasoning capabilities, while also considering models with different reasoning levels (see Table~\ref{tab:setup}).

We have utilized the ASAP7 library from \cite{asap7} in all of our synthesis experiments. The four properties we query (flip-flop count, clock gating, toggle activity, and reset style) are largely independent of the cell library. This allows us to prompt LLMs without providing a library and to receive answers that are \textbf{not} modulated by the LLM's understanding of the Liberty format utilized to describe cell libraries. The one library-dependent effect we observed concerns synchronous resets: ASAP7 has no synchronous-reset flip-flops, so Genus implements them with plain flip-flops and additional logic (Section~\ref{sec:reset}).

The counterexamples considered in our work synthesize in seconds on a legacy server equipped with an Intel(R) Xeon(R) Silver 4208 CPU and 128GB of memory. The larger designs require no more than 30 minutes to synthesize on the same machine and peak memory usage is less than 10GB.

\subsection{Flip-flop inference on Counterexamples}

We start by synthesizing all of our counterexamples and obtaining the ground truth value for the number of inferred flip-flops. This value is listed in the `Genus' column of Table~\ref{tab:ff_infer}. Note that all models are able to do some synthesis reasoning: all models get the baseline \texttt{cex1} exactly right, and GPT-5.6 Sol matches Genus exactly on six of the ten counterexamples and is within one flip-flop on three more. The remaining models tend to overestimate the number of flip-flops, which leaves room for improvement. Here, green corresponds to no deviation, red corresponds to additional FFs, and blue corresponds to fewer FFs.

The \texttt{cex4} design is one of three counterexamples (with \texttt{cex7} and \texttt{cex8}) that no model matched exactly; here, the closest answer, from GPT-5.6 Sol, is off by one flip-flop. What this example contains is two instances of 16-bit `flopped adders' (similarly to what is shown in Listing~\ref{lst:verilog}). However, both adders are provided the same inputs \texttt{a} and \texttt{b}, making them redundant. A modern synthesis tool is able to remove one of the instances without affecting functionality. Another example worth mentioning is \texttt{cex9}, in which we instantiate one adder but the inputs are \texttt{a} and \texttt{\raisebox{-0.01ex}{\scalebox{0.8}{$\sim$}}a}. This means that we are adding an arbitrary value to its own bitwise flipped value; the sum of these two quantities is always a constant (all ones), so the registered sum requires no flip-flops. Only GPT-5.6 Sol identified this invariant, whereas the other three models answered 13, the width of the adder's output as declared in the RTL.

Overall, GPT-5.6 Sol appears to be the strongest model on the counterexamples, and its only underestimate (\texttt{cex2}) is off by a single flip-flop. This is the only underestimate among the counterexamples in Table~\ref{tab:ff_infer}, and there is no clear explanation as to why or how the LLM answered 203 instead of 204. Even this apparently superior model, however, overestimates \texttt{cex8} by 12 flip-flops, exactly like the other three models.

\definecolor{better}{RGB}{225,235,250}

\definecolor{good}{RGB}{225,242,228}
\definecolor{warning}{RGB}{255,242,210}
\definecolor{bad}{RGB}{250,225,225}
\definecolor{baseline}{RGB}{240,240,240}
\definecolor{na}{RGB}{238,238,238}

\begin{table}[tb]
\centering
\begin{threeparttable}
    \caption{Evaluation of flip-flop inference for counterexamples.}
\begin{tabular}{|l|c|cccc|}
    \hline
    Dsgn / Tool & \cellcolor{baseline}Genus &
    GPT$*$ & GPT$\dagger$ & Gemini$\ddagger$ & Claude$\S$\\
    \hline \hline

    cex1.v & \cellcolor{baseline}31 &
    \cellcolor{good}31 (+0) &
    \cellcolor{good}31 (+0) &
    \cellcolor{good}31 (+0) &
    \cellcolor{good}31 (+0)\\

    cex2.v & \cellcolor{baseline}204 &
    \cellcolor{bad}223 (+19) &
    \cellcolor{better}203 (-1) &
    \cellcolor{bad}223 (+19) &
    \cellcolor{bad}223 (+19) \\

    cex3.v & \cellcolor{baseline}9 &
    \cellcolor{bad}21 (+12) &
    \cellcolor{good}9 (+0) &
    \cellcolor{bad}21 (+12) &
    \cellcolor{bad}21 (+12)\\

    cex4.v & \cellcolor{baseline}16 &
    \cellcolor{bad}44 (+28) &
    \cellcolor{bad}17 (+1) &
    \cellcolor{bad}44 (+28) &
    \cellcolor{bad}44 (+28)\\

    cex5.v & \cellcolor{baseline}16 &
    \cellcolor{bad}44 (+28) &
    \cellcolor{good}16 (+0) &
    \cellcolor{bad}36 (+20) &
    \cellcolor{bad}44 (+28)\\

    cex6.v & \cellcolor{baseline}16 &
    \cellcolor{bad}44 (+28) &
    \cellcolor{good}16 (+0) &
    \cellcolor{bad}36 (+20) &
    \cellcolor{bad}44 (+28)\\

    cex7.v & \cellcolor{baseline}12 &
    \cellcolor{bad}13 (+1) &
    \cellcolor{bad}13 (+1) &
    \cellcolor{bad}13 (+1) &
    \cellcolor{bad}13 (+1)\\

    cex8.v & \cellcolor{baseline}1 &
    \cellcolor{bad}13 (+12) &
    \cellcolor{bad}13 (+12) &
    \cellcolor{bad}13 (+12) &
    \cellcolor{bad}13 (+12)\\

    cex9.v & \cellcolor{baseline}0 &
    \cellcolor{bad}13 (+13) &
    \cellcolor{good}0 (+0) &
    \cellcolor{bad}13 (+13) &
    \cellcolor{bad}13 (+13)\\

    cex10.v & \cellcolor{baseline}2 &
    \cellcolor{bad}13 (+11) &
    \cellcolor{good}2 (+0) &
    \cellcolor{bad}13 (+11) &
    \cellcolor{bad}13 (+11)\\
    \hline
\end{tabular}
\begin{tablenotes}[flushleft]
\label{tab:ff_infer}
\footnotesize
\item Genus is the ground truth and baseline. GPT$*$ corresponds to GPT-5.4 mini. GPT$\dagger$ corresponds to GPT-5.6 Sol. Gemini$\ddagger$ corresponds to Gemini 3.6 Flash. Claude$\S$ corresponds to Claude Sonnet 5.
\end{tablenotes}
\end{threeparttable}
\end{table}

In order to better understand what synthesis capabilities of Genus are not understood by the LLMs, we have analyzed the synthesis logs and collected warning messages that relate to flip-flop inference. Each warning message has a code associated with it: GLO-12/GLO-13 messages are issued when a FF is replaced by a constant 0/1; GLO-32 corresponds to the deletion of sequential instances that do not drive any logic; GLO-40 is the elimination of combinational logic that is redundant; GLO-45 is issued when a FF feeds itself, becoming a constant; finally, CDFG-508 corresponds to the deletion of a register that is unused.

We emphasize that these messages are only warnings and do not prevent the synthesis process from terminating successfully. All of our counterexamples are synthesizable and trivially so; the RTL idioms used are very traditional. The number of messages for each example is plotted in Fig.~\ref{fig:warnings}. Note the blue bar for \texttt{cex2}, which explains the additional 19 FFs that three LLMs reported. Also note the bar for \texttt{cex7}, which explains the difference of 1. The same is true for \texttt{cex9}, where the 12 GLO-13 messages (sum bits that are constant 1) and the single GLO-12 message (a carry bit that is constant 0) together explain and match the results shown in Table~\ref{tab:ff_infer}. For other counterexamples, there are no direct matches. The practical consequence is that the largest discrepancies in Table~\ref{tab:ff_infer} are `silent' optimizations that do not become synthesis warning messages.

\pgfplotstableread[col sep=comma]{
Index,Circuit,GLO12,GLO13,GLO32,GLO40,GLO45,CDFG508
0,cex1,0,0,0,0,0,0
1,cex2,19,0,0,0,0,0
2,cex3,0,0,0,0,0,0
3,cex4,0,0,0,0,0,0
4,cex5,0,0,0,0,0,0
5,cex6,0,0,0,1,0,0
6,cex7,1,0,0,0,0,0
7,cex8,1,1,0,0,0,0
8,cex9,1,12,0,0,0,0
9,cex10,1,0,0,0,0,0
}\cwtable

\definecolor{cat1}{RGB}{0,114,178}     
\definecolor{cat2}{RGB}{230,159,0}     
\definecolor{cat3}{RGB}{0,158,115}     
\definecolor{cat4}{RGB}{213,94,0}      
\definecolor{cat5}{RGB}{86,180,233}    
\definecolor{cat6}{RGB}{204,121,167}   

\begin{figure}[tb]
\centering
\begin{tikzpicture}
\begin{axis}[
    width=0.9\columnwidth,
    height=0.45\columnwidth,
    ybar stacked,
    bar width=6pt,
    legend columns=6,
    ymin=0,
    ymax=21,
    xtick=data,
    xticklabels from table={\cwtable}{Circuit},
    x tick label style={
        rotate=45,
        anchor=east,
        font=\footnotesize
    },
    ylabel={Warnings},
    legend style={
        at={(0.5,1.02)},
        anchor=south,
        legend columns=4,
        draw=none,
        font=\footnotesize
    },
    ymajorgrids,
    grid=major,
]

\addplot+[
    fill=cat1,
    draw=black
]
table[x=Index,y=GLO12]{\cwtable};

\addplot+[
    fill=cat2,
    draw=black
]
table[x=Index,y=GLO13]{\cwtable};

\addplot+[
    fill=cat3,
    draw=black
]
table[x=Index,y=GLO32]{\cwtable};

\addplot+[
    fill=cat4,
    draw=black
]
table[x=Index,y=GLO40]{\cwtable};

\addplot+[
    fill=cat5,
    draw=black
]
table[x=Index,y=GLO45]{\cwtable};

\addplot+[
    fill=cat6,
    draw=black
]
table[x=Index,y=CDFG508]{\cwtable};

\legend{GLO-12,GLO-13,GLO-32,GLO-40,GLO-45,CDFG-508}
\end{axis}
\end{tikzpicture}
\caption{Number of warnings issued by Genus as it synthesizes our counterexamples.}
\label{fig:warnings}
\end{figure}
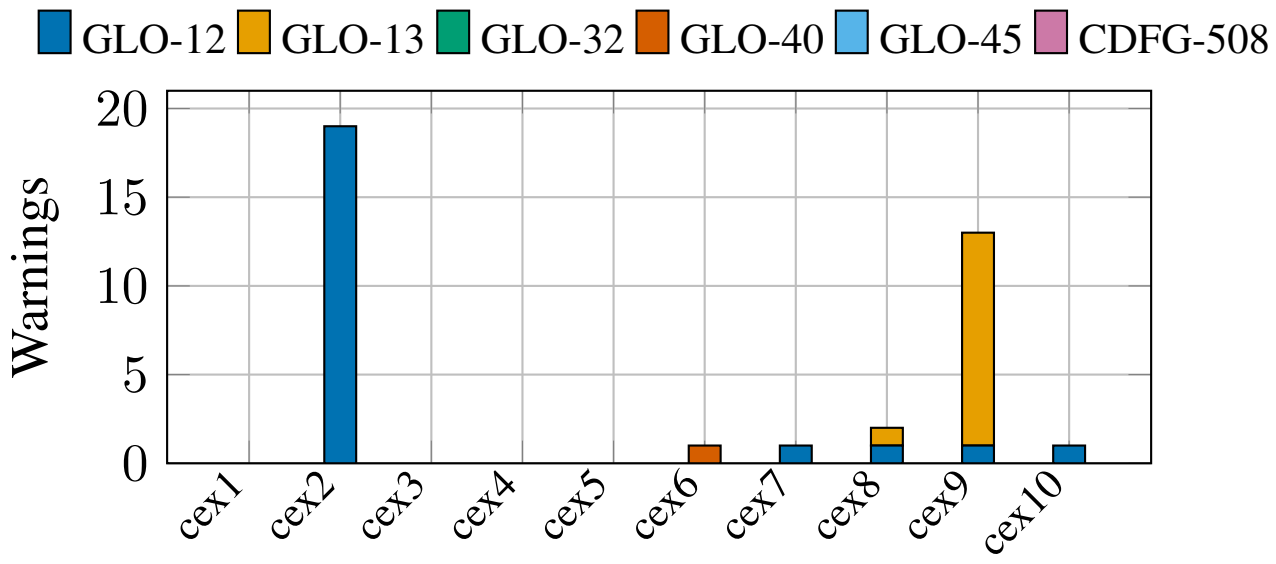

\subsection{Flip-flop and Clock Gating Inference on Larger Designs}

Next, we consider larger designs; the results are summarized in Table~\ref{tab:ff_infer2}. We asked the LLMs to report the total number of flip-flops inferred as well as how many of those would be clock gated. The results vary across designs and models, with many predictions in close agreement with Genus but not always. Cells are colored by the larger of the two relative deviations from Genus (gated count and total count): green for at most 2\%, yellow for more than 2\% and at most 20\%, and red for more than 20\%.

The most challenging design is \texttt{rsa1}, for which the three more capable models all reported 24,787 FFs, more than 11$\times$ the 2,190 FFs inferred by Genus. We hypothesize that the models are misled by a memory-like construct in that design (it contains multiple instances of modules called `b\_ram', which in fact are not BRAMs). Another memory-related case is GPT-5.4 mini analyzing the \texttt{aes2} circuit: it concluded that the design would contain memories instead of FFs, and therefore arrived at a lower number of FFs. The other three models handled this design relatively well.

GPT-5.6 Sol declined to provide an answer for the \texttt{rsa2} circuit under Prompts~\#2 and~\#3, although it did answer Prompt~\#4 (Table~\ref{tab:reset_infer}). The design contains a DesignWare component for a divider, which the model treated as an undefined module whose implementation can only be inferred if a target library is provided. Such components are foundational IP that modern synthesis tools support natively, so the refusal points to a gap in the model's knowledge of the tool flow.

\begin{figure}[tb]
\centering
\begin{tikzpicture}
\begin{axis}[
    width=0.9\columnwidth,
    height=0.45\columnwidth,
    ybar stacked,
    bar width=6pt,
    ymin=0,
    xtick=data,
    xticklabels from table={\datatable}{Circuit},
    x tick label style={
        rotate=45,
        anchor=east,
        font=\footnotesize
    },
    ylabel={Warnings},
    legend style={
        at={(0.5,1.02)},
        anchor=south,
        legend columns=6,
        draw=none,
        font=\footnotesize
    },
    ymajorgrids,
    grid=major,
]

\addplot+[
    fill=cat1,
    draw=black
]
table[x=Index,y=GLO12]{\datatable};

\addplot+[
    fill=cat2,
    draw=black
]
table[x=Index,y=GLO13]{\datatable};

\addplot+[
    fill=cat3,
    draw=black
]
table[x=Index,y=GLO32]{\datatable};

\addplot+[
    fill=cat4,
    draw=black
]
table[x=Index,y=GLO40]{\datatable};

\addplot+[
    fill=cat5,
    draw=black
]
table[x=Index,y=GLO45]{\datatable};

\addplot+[
    fill=cat6,
    draw=black
]
table[x=Index,y=CDFG508]{\datatable};

\legend{GLO-12,GLO-13,GLO-32,GLO-40,GLO-45,CDFG-508}

\end{axis}
\end{tikzpicture}

\caption{Number of warnings issued by Genus as it synthesizes our crypto designs.}
\label{fig:warnings2}
\end{figure}
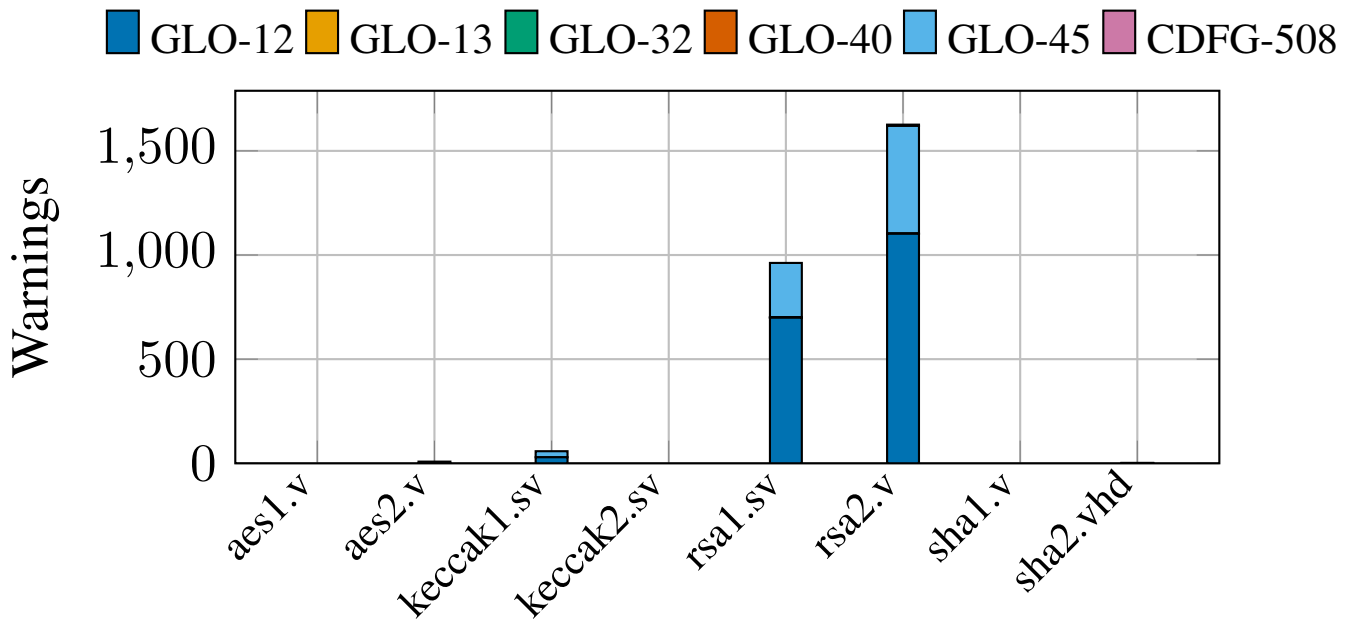

Finally, for the experiments on the curated designs, we have also collected the synthesis warnings issued by Genus, shown in~Fig.~\ref{fig:warnings2}. They help to \emph{partially} explain the mispredictions.

\begin{table*}[tb]
    \centering
    \caption{FF and clock gating evaluation. Each cell contains gated / total FF count.}
    \begin{tabular}{|l|c|cccc|}
        \hline
        Design / Tool &
        \cellcolor{baseline}Genus &
        GPT$*$ & GPT$\dagger$ & Gemini$\ddagger$ & Claude$\S$\\
        \hline \hline

        aes1.v &
        \cellcolor{baseline}0/128 &
        \cellcolor{good}0/128 &
        \cellcolor{good}0/128 &
        \cellcolor{good}0/128 &
        \cellcolor{good}0/128\\

        aes2.v &
        \cellcolor{baseline}2845/2987 &
        \cellcolor{bad}0/180 &
        \cellcolor{good}2856/2988 &
        \cellcolor{warning}2458/2468 &
        \cellcolor{good}2856/2988 \\

        keccak1.sv &
        \cellcolor{baseline}2665/2668 &
        \cellcolor{bad}0/1359 &
        \cellcolor{good}2697/2697 &
        \cellcolor{good}2693/2697 &
        \cellcolor{good}2697/2697\\

        keccak2.sv &
        \cellcolor{baseline}805/809 &
        \cellcolor{good}800/809 &
        \cellcolor{good}805/809 &
        \cellcolor{good}805/809 &
        \cellcolor{good}805/809\\

        rsa1.sv &
        \cellcolor{baseline}2187/2190 &
        \cellcolor{bad}0/201 &
        \cellcolor{bad}24019/24787 &
        \cellcolor{bad}24019/24787 &
        \cellcolor{bad}24019/24787\\

        rsa2.v &
        \cellcolor{baseline}1588/2660 &
        \cellcolor{bad}512/1448 &
        \cellcolor{na}N/A &
        \cellcolor{bad}3209/4804 &
        \cellcolor{bad}1158/4256\\

        sha1.v &
        \cellcolor{baseline}1798/1806 &
        \cellcolor{bad}0/1812 &
        \cellcolor{good}1808/1812 &
        \cellcolor{good}1804/1812 &
        \cellcolor{good}1808/1812\\

        sha2.vhd &
        \cellcolor{baseline}3200/3202 &
        \cellcolor{bad}0/2070 &
        \cellcolor{warning}3174/3718 &
        \cellcolor{good}3232/3236 &
        \cellcolor{good}3175/3179\\

        \hline
    \end{tabular}
    \label{tab:ff_infer2}
\end{table*}

\pgfplotstableread[col sep=comma]{
Index,Circuit,GLO12,GLO13,GLO32,GLO40,GLO45,CDFG508
0,aes1.v,0,0,0,0,0,0
1,aes2.v,1,0,0,7,0,0
2,keccak1.sv,29,0,0,0,29,0
3,keccak2.sv,0,0,0,0,0,0
4,rsa1.sv,699,1,1,0,261,0
5,rsa2.v,1102,1,0,0,517,6
6,sha1.v,0,0,0,0,0,0
7,sha2.vhd,0,0,0,1,0,1
}\datatable

\subsection{Toggle Analysis}

Average and max toggle rate results are important metrics because they give the designer a dynamic power consumption proxy. From these results, designers can then perform more targeted power-saving techniques. We evaluated if LLMs can deduce flip-flop toggle rates assuming a 2\% probability of the inputs toggling.

\begin{table}[tb]
    \centering
    \caption{Genus-obtained toggle rates (\%) for flip-flops as min/avg/max.}
    \begin{tabular}{|l|cc|}
        \hline
        Dsgn / Tool & Genus (vectorless 2\%) &  Genus (vector-based 2\%) \\
        \hline \hline
        aes1.v & 100.0 / 100.0 / 100.0 & 49.21 / 49.72 / 50.23 \\
        aes2.v & 0.059 / 7.542 / 48.89 & 0.000 / 5.576 / 45.47 \\
        keccak1.sv & 2.488 / 42.61 / 60.00 & 0.276 / 31.70 / 51.17 \\
        keccak2.sv & 13.72 / 69.71 / 70.28 & 4.706 / 12.83 / 17.80 \\
        rsa1.sv & 1.560 / 2.985 / 42.24 & 0.541 / 1.665 / 18.53  \\
        rsa2.v & 0.000 / 4.291 / 30.89 & 0.000 / 1.052 / 31.73 \\
        sha1.v & 0.100 / 7.354 / 28.71 &  0.000 / 1.812 / 23.28\\
        sha2.vhd & 19.37 / 26.96 / 36.75 & 0.000 / 0.868 / 36.13 \\
        \hline
    \end{tabular}
    \label{tab:genustoggle}
\end{table}

We have two baselines as reported in Table~\ref{tab:genustoggle}. The first is a static vectorless computation that assumes a 2\% toggle rate for inputs. The vectorless approach fails to estimate complex combinational circuits such as \texttt{aes1.v}, with a 100\% toggle due to the sheer amount of reconvergences present -- this is a known limitation of vectorless approaches. Next, we also performed a simulation-based estimation of toggle activity from a vector-based VCD simulation of 1M cycles per design. Generally speaking, the vectorless approach is valuable because it is fast, but it is only a prediction of the true toggle values. The vector-based approach is onerous (in the sense that it requires a representative simulation) for large designs with very complex features. In the remainder of this section, we treat the vector-based result as the reference, because the vectorless result is itself an estimate.

The results in Table~\ref{tab:toggles} reveal clear patterns for how the LLMs approach the problem. For the \texttt{aes1.v} design, all models except GPT-5.4 mini reported close to 50\% activity. They most likely recognized the crypto behavior of the circuits and assumed 50\% avalanche behavior, which matches the vector-based result for this design. On complex circuits such as \texttt{aes2.v} and \texttt{sha1.v}, the models' max toggle rates differ from the VCD simulation.  Table~\ref{tab:toggle_err} quantifies the agreement for all designs: it reports the absolute error of the average FF toggle rate, in percentage points, for each LLM. An important observation is that the LLM errors are inconsistent: every model is within one percentage point of the reference on some designs and off by more than 25 percentage points on at least one other. On \texttt{keccak1.sv}, for example, all four models report averages between 2.0\% and 12.3\% against a reference of 31.7\%. An LLM's average toggle rate can therefore serve as a rough sanity check, but not as a substitute for simulation-based activity data in power analysis.

As a general remark, estimating toggle rates is the most demanding of the four tasks, and therefore the one with the most room for future progress.

\begin{table*}[tb]
    \centering
    \begin{tabular}{|l|cccc|}
        \hline
        Design/LLM & GPT$*$ & GPT$\dagger$ & Gemini$\ddagger$ & Claude$\S$ \\
        \hline \hline
        aes1.v &  20.00/20.00/20.00 & 49.72/49.72/49.72 & 49.72/49.72/49.72 & 49.71/49.72/49.73\\
        aes2.v & 0.000/2.250/50.00 & 0.000/0.010/2.030 & 0.010/0.070/0.730 & 0.00/0.08/1.17 \\
        keccak1.sv & 2.000/2.000/2.000 & 0.270/3.710/15.84 & 2.000/2.040/100.0 & 1.40/12.34/17.04 \\
        keccak2.sv & 2.000/2.000/2.000 & 1.420/12.46/16.98 & 10.53/47.11/89.47 & 0.09/0.357/0.818 \\
        rsa1.sv & 0.000/2.000/2.000 & N/A & 0.000/12.40/50.00 & 0.00/3.23/96.20 \\
        rsa2.v & 0.000/2.000/2.000 & N/A & 0.000/2.853/50.00 & 0.00/4.29/25.00 \\
        sha1.v & 2.000/4.370/50.00 & 0.000/0.040/2.000 & 0.050/1.290/5.880 & 0.02/1.17/6.25 \\
        sha2.vhd & 2.000/4.380/10.94 & 0.000/0.870/27.32 & 0.250/2.160/64.36 & 0.0/26.41/67.98 \\
        \hline
    \end{tabular}
    \caption{Toggle rates (\%) for flip-flops as min/avg/max (values rounded for presentation).}
    \label{tab:toggles}

\end{table*}

\begin{table}[tb]
\centering
\caption{Absolute error (percentage points) of the average FF toggle rate against the vector-based reference.}
\label{tab:toggle_err}
\footnotesize
\begin{tabular}{|l|c|cccc|}
\hline
Design & GPT$*$ & GPT$\dagger$ & Gemini$\ddagger$ & Claude$\S$ \\
\hline\hline
aes1.v & 29.72 & 0.00 & 0.00 & 0.00 \\
aes2.v & 3.33 & 5.57 & 5.51 & 5.50 \\
keccak1.sv & 29.70 & 27.99 & 29.66 & 19.36 \\
keccak2.sv & 10.83 & 0.37 & 34.28 & 12.47 \\
rsa1.sv & 0.33 & N/A & 10.73 & 1.56 \\
rsa2.v & 0.95 & N/A & 1.80 & 3.24 \\
sha1.v & 2.56 & 1.77 & 0.52 & 0.64 \\
sha2.vhd & 3.51 & 0.00 & 1.29 & 25.54 \\
\hline
Median & 3.42 & 1.07 & 3.65 & 4.37 \\
\hline
\end{tabular}
\end{table}

Finally, on this prompt, LLMs often adopt tool-like strategies, generating a Python equivalent of the presented circuit and then running thousands of Monte Carlo cycles to derive the numbers. Claude Sonnet 5's logs do show that it tried to invoke Icarus Verilog. GPT-5.6 Sol benefited from a refined prompt clarifying that resets should be treated as regular inputs. For two circuits that are in fact synthesizable, the same model incorrectly flagged unreachable logic, an area where better grounding could help.

\subsection{Reset Classification Analysis}\label{sec:reset}

Table~\ref{tab:reset_infer} presents the results of Prompt~\#4, evaluating how LLMs classify flip-flops into asynchronous reset, synchronous reset, and ``plain'' register categories (\ie simple D flip-flops). The total FF count results are omitted since all models were able to sum correctly the three categories. The three more capable models recognize standard asynchronous sensitivity lists somewhat reliably: on \texttt{aes1.v}, \texttt{aes2.v}, \texttt{sha1.v}, and \texttt{sha2.vhd}, their per-category counts differ from Genus by at most about 1\% of the flip-flops. Their counts, however, follow the RTL text rather than what the synthesized netlist would show. On \texttt{keccak1.sv}, all three report 29 more asynchronous-reset flip-flops than Genus, which matches the 29 flip-flops Genus removes as constant (29 GLO-12 and 29 GLO-45 warnings in Fig.~\ref{fig:warnings2}). On the other hand, GPT-5.4 mini returns counts that are far too small on every design, indicating its inability to answer the prompt correctly.

An important implementation detail is that the ASAP7 cell library provides plain flip-flops and asynchronous reset flip-flops, but lacks dedicated synchronous reset cells. Genus compensates for this by using plain flops and MUX logic. Because the LLMs are prompted without target cell library constraints, they evaluate synchronous resets purely from the provided RTL. In other words, the models assume the cell library would contain synchronous reset cells, which is a fair assumption. As a consequence, synchronous resets that a model identifies in the RTL (e.g., 9 flip-flops in \texttt{keccak2.sv} and 540 to 1039 in \texttt{rsa2.v}) appear as deviations in Table~\ref{tab:reset_infer}, even though Genus implements them as plain flip-flops with additional logic; these entries should be read with this library bias in mind.

On the larger designs \texttt{rsa1.sv} and \texttt{rsa2.v}, the reset analysis inherits the flip-flop overestimates already seen in Table~\ref{tab:ff_infer2}. For \texttt{rsa1.sv}, GPT-5.6 Sol, Gemini 3.6 Flash, and Claude Sonnet 5 all report exactly 6642 asynchronous-reset and 18145 no-reset flip-flops, which add up to the same 24,787 flip-flops they reported for the clock gating prompt. We hypothesize that the same memory-like \texttt{b\_ram} construct is responsible for both overestimates.

\begin{table*}[tb]
\centering
\begin{threeparttable}

    \begin{tabular}{|l|c|cccc|}
        \hline
        Design & \cellcolor{baseline}Genus &
        GPT$*$ & GPT$\dagger$ & Gemini$\ddagger$ & Claude$\S$\\
        \hline \hline

        aes1.v & \cellcolor{baseline}0/0/128 &
        \cellcolor{bad}0/1/0 &
        \cellcolor{good}0/0/128 &
        \cellcolor{good}0/0/128 &
        \cellcolor{good}0/0/128 \\

        aes2.v & \cellcolor{baseline}2987/0/0 &
        \cellcolor{bad}14/0/25 &
        \cellcolor{good}2988/0/0 &
        \cellcolor{good}2988/0/0 &
        \cellcolor{good}2988/0/0 \\

        keccak1.sv & \cellcolor{baseline}2668/0/0 &
        \cellcolor{bad}3/2/2 &
        \cellcolor{good}2697/0/0 &
        \cellcolor{good}2697/0/0 &
        \cellcolor{good}2697/0/0 \\

        keccak2.sv & \cellcolor{baseline}0/0/809 &
        \cellcolor{bad}4/1/1 &
        \cellcolor{warning}0/9/800 &
        \cellcolor{warning}0/9/800 &
        \cellcolor{warning}0/9/800 \\

        rsa1.sv & \cellcolor{baseline}14/0/2176 &
        \cellcolor{bad}1/16/11 &
        \cellcolor{bad}6642/0/18145 &
        \cellcolor{bad}6642/0/18145 &
        \cellcolor{bad}6642/0/18145 \\

        rsa2.v & \cellcolor{baseline}559/0/2101 &
        \cellcolor{bad}8/14/15 &
        \cellcolor{bad}582/1039/3184 &
        \cellcolor{bad}582/1038/3184 &
        \cellcolor{bad}583/540/2373 \\

        sha1.v & \cellcolor{baseline}1806/0/0 &
        \cellcolor{bad}4/0/0 &
        \cellcolor{good}1812/0/0 &
        \cellcolor{good}1812/0/0 &
        \cellcolor{good}1812/0/0 \\

        sha2.vhd & \cellcolor{baseline}35/0/3167 &
        \cellcolor{bad}0/9/39 &
        \cellcolor{good}36/0/3168 &
        \cellcolor{good}68/0/3168 &
        \cellcolor{good}68/0/3168 \\
        \hline
    \end{tabular}
\end{threeparttable}
    \caption{Reset evaluation. Each cell contains Async Res/Sync Res/NoReset. Cells are colored by the summed per-category deviation from Genus, relative to the Genus FF count: green for at most 2\%, yellow for at most 20\%, red above 20\%.}
    \label{tab:reset_infer}
\end{table*}

\section{Discussion}
\label{sec:discussion}

We have made several interesting observations while conducting the experiments of this report, grouped below by theme.

\textbf{Domain knowledge and input assumptions.} LLMs often understood that the large designs are cryptographic and tried to infer domain-specific properties (\eg, avalanche) instead of performing simple bit toggling arithmetic and propagating that over the sequential stages. Domain knowledge helps when the design implements a textbook algorithm, and it produced the correct average toggle rate for \texttt{aes1.v}. However, such insight cannot be relied on for arbitrary logic or algorithms. Similarly, LLMs understood that control registers that are directly writable from the design's interface can \emph{inherit} the toggle rate of the inputs (see the many 2\% entries in Table~\ref{tab:toggles}). This is a reasonable first-order approximation, but not sufficient on its own.

\textbf{Consistency across prompts.} The flip-flop total is a deterministic property of a design, and Prompts~\#2 and~\#4 both ask for it. Yet the models do not always report the same total for the same design: Claude Sonnet 5 reports 4256 flip-flops for \texttt{rsa2.v} in Table~\ref{tab:ff_infer2} and 3496 in Table~\ref{tab:reset_infer}, GPT-5.6 Sol reports 3718 and 3204 for \texttt{sha2.vhd}, and the totals of GPT-5.4 mini differ between the two prompts by several factors. While we cannot tell whether this stems from sampling non-determinism or from sensitivity to the wording of the prompt, an answer that changes with the question suggests that the model is not computing the property from the logic.

\textbf{Tool use.} Claude Sonnet 5 often translated the design into a Python model and simulated or interpreted that model instead of the RTL. For toggle analysis, it ran thousands of Monte Carlo cycles, and it once attempted to run Icarus Verilog on its own, a feature we had never used in this report or any of our experiments outside of it. This approach may explain some of the toggle estimates that are close to the vector-based reference. It also means that such an answer is only as good as the model's translation of the RTL into another language, which is precisely the step this report questions.

\textbf{Model tiers.} While the lightweight GPT-5.4 mini has more limited capability on this domain, the production and flagship models reach a substantially higher level of reasoning. GPT-5.6 Sol is clearly ahead on the counterexamples (six exact matches versus one for each of the other models), whereas on the larger designs the three advanced models perform similarly. The three advanced models share similar pitfalls and areas with room for improvement (\eg memory constructs), suggesting that targeted improvements could benefit all of them.

\section{Practical Guidance for LLM-Assisted RTL Design} \label{sec:guidance}

While many results we have shown imply that LLMs have difficulty in interpreting RTL constructs, we do not argue against using LLMs to write RTL. We argue for treating an LLM's \emph{explanation} of RTL differently from its \emph{generation} of RTL. From this angle, we summarize the implications for engineers who use LLMs in their design flows.

Treat claims about the corresponding synthesized netlist as \textbf{hypotheses}. Flip-flop counts, clock-gating coverage, reset classification, and activity estimates produced by an LLM should be treated as estimates. Our counterexamples synthesize in seconds and the largest curated design in under 30 minutes, so checking an LLM's claim with a synthesis run is almost always cheaper than acting on a wrong one. Naturally, we assume a design is hierarchical and modular, allowing for piece-wise synthesis of its modules (i.e., bottom-up synthesis).

Know the idioms where text and logic diverge. All models agreed with Genus on the baseline counterexample, and the three more capable models agreed on \texttt{aes1.v}, \texttt{keccak2.sv}, and \texttt{sha1.v}. They diverged where the meaning of the RTL depends on synthesis semantics: parameter overrides combined with narrower ports (\texttt{cex3}), duplicated instances driven by the same inputs (\texttt{cex4}), logical invariants, etc. A simple fix is to turn these shortcomings into \textbf{rules} or skills, i.e., prevent LLM-generated code from relying on or employing these constructs.

We do note that LLMs \textbf{read names} (identifiers), while synthesis tools read the actual logic. The largest absolute error in this report (\texttt{rsa1.sv}, more than 11$\times$ too many flip-flops) coincides with modules named \texttt{b\_ram} that are not memories, and GPT-5.4 mini inferred memories in \texttt{aes2.v} where there are none. Misleading identifiers can steer an LLM's analysis whereas synthesis is agnostic with respect to identifier names.

If using LLM activity estimation at all, use \textbf{relative comparisons} instead of absolute values. We have shown that each model's average toggle rate was within one percentage point of simulation on some designs and off by more than 25 percentage points on another. However, presenting two versions of the same design to the same model and asking which one has less activity is still a reasonable question. This type of relative comparison can be sufficient for a model assigned as a critic to perform its job.

Pick models deliberately, and prompt more than once. The lightweight model considered in this report disagreed with Genus on most designs, and even the strongest model reported different flip-flop totals for the same design under different prompts (non-determinism). When an LLM's analysis matters, use a capable model, compare answers across prompts, and treat disagreement as an immediate red flag. Be mindful of routing when using services that do automatic model re-routing.

\section{Conclusion}\label{sec:conclusion}

To conclude, our results show that frontier LLMs handle straightforward RTL well but do not yet reason reliably about what RTL becomes after synthesis: on code whose meaning depends on synthesis semantics, their answers follow the RTL text and miss the optimizations a synthesis tool performs, leading to errors in flip-flop inference, clock gating, toggle propagation, and, to a lesser extent, reset styles. The improvements in LLM reasoning over recent years have been impressive (for instance, GPT-6 Astra answers all ten counterexamples correctly, whereas GPT-5.6 Sol misses four; see the Appendix), and the remaining inconsistencies point to concrete next steps. Some of those inconsistencies can be attributed to the probabilistic decoding (sampling) of LLMs; some of these could be addressed if the LLMs were specialized instead of generic models. We believe this report is among the first to evaluate how LLMs reason about the synthesis outcomes of RTL, and that its results can contribute to steering the creation of next-generation LLMs for chip design.

\appendices
\section*{Appendix: The GPT-6 Astra Model}

OpenAI released GPT-6 Astra as this report was being finalized. We submitted all ten counterexamples to it with Prompt~\#1, and it returned the correct flip-flop count for every one of them. Table~\ref{tab:astra} shows the four counterexamples that GPT-5.6 Sol had answered incorrectly (Table~\ref{tab:ff_infer}), together with the number of tokens GPT-6 Astra consumed per query. These correct answers required substantial reasoning; for instance, the query for \texttt{cex2} consumed 799 tokens to produce a single number.

\begin{table}[h]
\centering
\caption{GPT-6 Astra on the four counterexamples that GPT-5.6 Sol answered incorrectly (FF counts and tokens per query).}
\label{tab:astra}
\begin{tabular}{|l|c|c|c|c|}
\hline
Design & Genus & GPT-5.6 Sol & GPT-6 Astra & Astra tokens \\
\hline\hline
cex2.v & 204 & 203 & 204 & 799 \\
cex4.v & 16 & 17 & 16 & 330 \\
cex7.v & 12 & 13 & 12 & 272 \\
cex8.v & 1 & 13 & 1 & 559 \\
\hline
\end{tabular}
\end{table}

We then took the worst performing results from Table~\ref{tab:ff_infer2}, i.e., the \texttt{rsa1.sv} design, and evaluated it as well using GPT-6 Astra. After prompt refinement, instructing the model to offer its best estimate, it answered 2,216 FFs, 1.2\% above the 2,190 FFs inferred by Genus. A single query consumed approximately 40K tokens. This result matters for routing techniques~\cite{fu2025r2refficientlynavigatingdivergent,moslem2026dynamicmodelroutingcascading} that dispatch queries to different models: for \texttt{rsa1.sv}, the answers of the five models range from 91\% below the ground truth (GPT-5.4 mini) to 1032\% above it (GPT-5.6 Sol, Gemini 3.6 Flash, and Claude Sonnet 5). A router that sends this design to the wrong model may return an answer that is off by an order of magnitude.

\bibliography{main}
\bibliographystyle{IEEEtran}

\end{document}